\documentclass[trackchanges, twocolumn]{aastex701}

\defcitealias{2025NatAs...9.1672Y}{Y25}
\defcitealias{2026arXiv261107405H}{H26}

\usepackage{comment}

\begin{document}

\title{Comment on ``No Significant Rotation of the Spiral Structure in the IM Lup Protoplanetary Disk''}

\author[orcid=0000-0001-8002-8473]{Tomohiro C. Yoshida}
\affiliation{Dipartimento di Fisica, Universit\`a degli Studi di Milano, Via Celoria 16, 20133 Milano, Italy}
\email[show]{tomohiroyoshida.astro@gmail.com}

\author[orcid=0000-0002-7058-7682]{Hideko Nomura}
\affiliation{National Astronomical Observatory of Japan, 2-21-1 Osawa, Mitaka, Tokyo 181-8588, Japan}
\affiliation{Astronomical Science Program, The Graduate University for Advanced Studies (SOKENDAI), 2-21-1 Osawa, Mitaka, Tokyo 181-8588, Japan}
\email{hideko.nomura@nao.ac.jp}

\author[orcid=0000-0003-1958-6673]{Kiyoaki Doi}
\affiliation{Max Planck Institute for Astronomy, K\"onigstuhl 17, 69117 Heidelberg, Germany}
\email{doi.kiyoaki.astro@gmail.com}

\author[orcid=0000-0001-6378-7873]{Marcelo Barraza-Alfaro}
\affiliation{Niels Bohr International Academy, Niels Bohr Institute, Blegdamsvej 17, DK-2100 Copenhagen {\O}, Denmark}
\email{m.barraza.alfaro@gmail.com}

\author[orcid=0000-0003-1534-5186]{Richard Teague}
\affiliation{Department of Earth, Atmospheric and Planetary Sciences, Massachusetts Institute of Technology, 77 Massachusetts Avenue, Cambridge, MA 02139, USA}
\email{rteague@mit.edu}

\author[orcid=0000-0002-2026-8157]{Kenji Furuya}
\affiliation{RIKEN Pioneering Research Institute, 2-1 Hirosawa, Wako, Saitama 351-0198, Japan}
\email{kenji.furuya@riken.jp}

\author[orcid=0000-0003-4099-6941]{Yoshihide Yamato}
\affiliation{RIKEN Pioneering Research Institute, 2-1 Hirosawa, Wako, Saitama 351-0198, Japan}
\email{yyamato.as@gmail.com}

\author[orcid=0000-0002-6034-2892]{Takashi Tsukagoshi}
\affiliation{Faculty of Engineering, Ashikaga University, 268-1 Omae-cho, Ashikaga, Tochigi 326-8558, Japan}
\email{takashi.tsukagoshi.astro@gmail.com}

\begin{abstract}

Time-domain analysis of protoplanetary disk structures provides insights into the physical processes operating in disks. \citet{2025NatAs...9.1672Y} reported the detection of winding motion of spiral structures in the dust continuum disk around IM Lup and found that the inferred pattern speeds were consistent with local Keplerian rotation. 
Recently, \citet{2026arXiv261107405H} reanalyzed the same observations using different disk geometries, found that the inferred spiral pattern speeds are consistent with zero within the uncertainties, and concluded that the previously inferred Keplerian rotation was an artifact.
Here we perform an additional analysis using different geometries and the same method as in the original study.
We confirm that the inferred pattern speed profiles depend non-negligibly on the adopted geometry.
However, we find that almost all previously suggested geometries still support Keplerian rotation of the spirals.
\end{abstract}



\section{Introduction}

Time-domain observations of protoplanetary disks can help identify the physical mechanisms that produce their substructures. 
In \citet[hereafter Y25]{2025NatAs...9.1672Y}, we measured the motion of the spiral arms in the IM Lup protoplanetary disk using four epochs of ALMA continuum observations. We fitted a radial pattern speed profile by rotating a high-resolution DSHARP image and comparing it with later images at a common resolution. We also estimated the pattern speed independently at each radius. Both analyses yielded profiles consistent with local Keplerian rotation.

\citet[hereafter H26]{2026arXiv261107405H} reanalyzed the same observations using a similar radius-by-radius method and a Fourier analysis of the $m=2$ phase. They recovered a near-Keplerian profile with the geometry adopted in \citetalias{2025NatAs...9.1672Y} but found no significant rotation with their own epoch-dependent geometry. They attributed the previously reported motion to an artifact.

\section{Analysis}

{\catcode`\&=11
\gdef\citeIzquierdo{\citet{2023A&A...674A.113I}}
\gdef\citePaneque{\citet{2024A&A...684A.174P}}
}

\begin{figure*}[htbp]
    \centering
    \includegraphics[width=\textwidth]{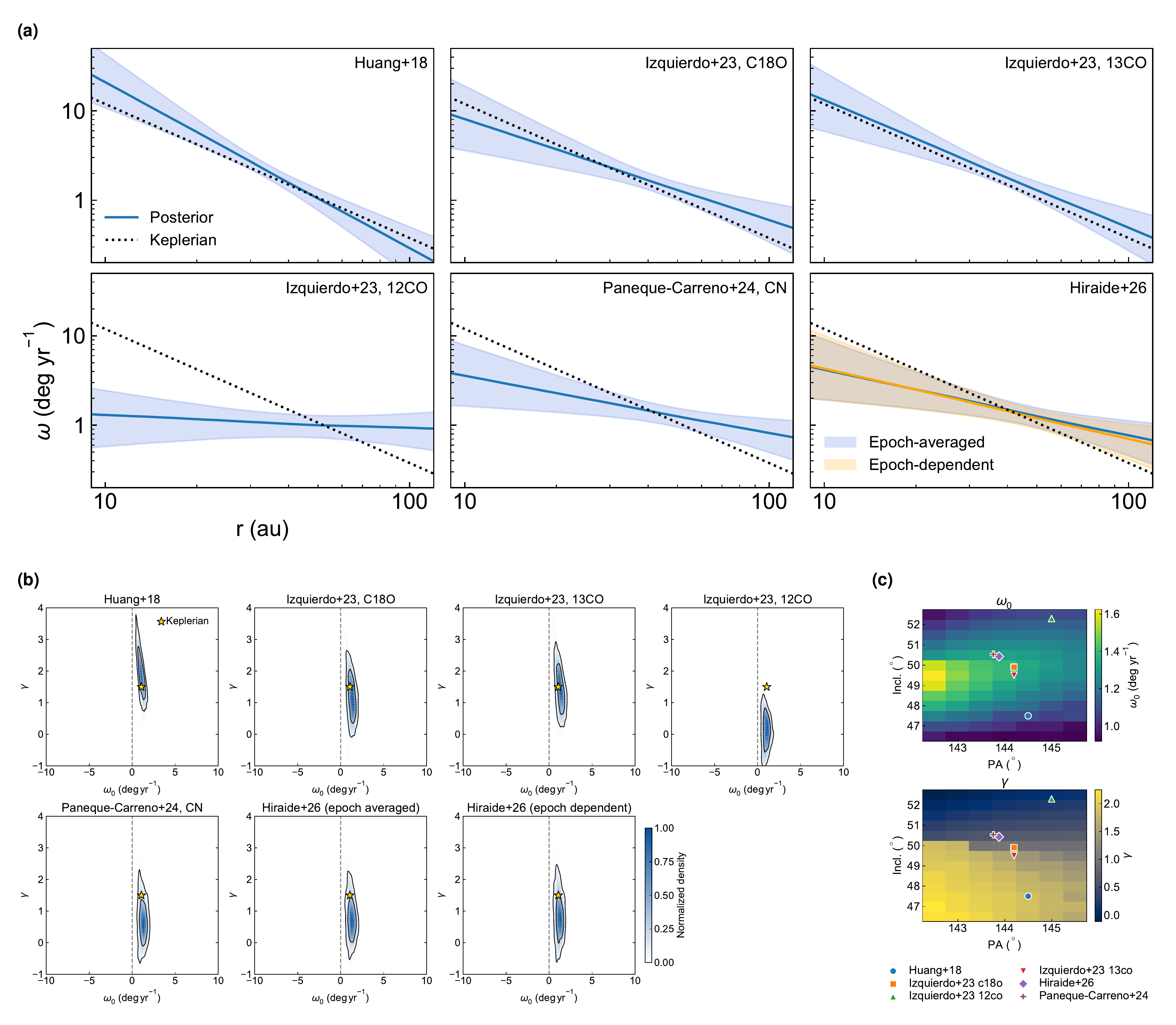}
    \caption{(a) Pattern speed curves for the various geometries. The shaded area and solid line show the 16th--84th percentile interval and the median of the posterior at each radius, respectively. The dotted line indicates the local Keplerian speed around the central star. (b) KDE results for the posterior. The plotted range corresponds to the full prior range of each parameter. The first and second contours correspond to the 95\% and 68\% highest-density intervals, respectively. The star marks the parameters for Keplerian rotation. (c) Optimized parameters of the pattern speed curve for a grid of geometries. Markers indicate geometries from the literature.  }
    \label{fig:geometry}
\end{figure*}

We repeated the \citetalias{2025NatAs...9.1672Y} image-fitting analysis across published disk geometries.
We used six different geometries from \citet{2018ApJ...869L..42H}, \citeIzquierdo, \citetalias{2026arXiv261107405H}, and \citePaneque.
In \citetalias{2026arXiv261107405H}, geometries are not fixed across epochs.
However, using the same geometries is more physically motivated.
In this analysis, we used the average of the four values in \citetalias{2026arXiv261107405H} as a representative value, in addition to the epoch-dependent geometries.
Among the available literature values, we do not use those of \citet{2026ApJ...998..225A}, since they are based on the same method and data as \citetalias{2026arXiv261107405H}, resulting in very similar values.
We essentially performed the same analysis as \citetalias{2025NatAs...9.1672Y}, except for the following two points.
First, for simplicity, we adopt a pure power-law profile for the pattern speed as a function of radius,
\begin{equation}
\omega = \omega_0\left( \frac{r}{50\ {\rm au}} \right)^{-\gamma},
\end{equation}
where $\omega_0$ and $\gamma$ are free parameters.
Second, we now use uniform priors on $\omega_0$ and $\gamma$ over the ranges $[-10, 10]\ {\rm deg\ yr^{-1}}$ and $[-1, 4]$, respectively, instead of the logarithmic prior used in \citetalias{2025NatAs...9.1672Y}.
The prior on $\omega_0$ now allows exactly zero rotation as well as rotation in the direction opposite to the disk rotation.
We followed the original workflow of the ``image-fitting'' method: we first rotated the deprojected high-resolution DSHARP image, convolved it with a common beam of $0\farcs17$ in the disk plane (rather than the original $0\farcs15$, so that all geometries could be compared fairly), and compared it with the deprojected images in terms of $\chi^2$ at radii of $0\farcs065-0\farcs7$.
The resulting posterior of $\omega(r)$ is plotted in Figure \ref{fig:geometry}(a).
As an alternative representation, we also plot the kernel density estimate (KDE) of the posteriors for each geometry over the full prior range in the $(\omega_0, \gamma)$ plane in Figure \ref{fig:geometry}(b).

Overall, there are non-negligible differences among the adopted geometries.
However, in all cases except the \citet{2023A&A...674A.113I} ($\rm ^{12}CO$) geometry, we obtained rotation curves roughly consistent with Keplerian rotation, including a reproduction of the results of \citetalias{2025NatAs...9.1672Y}.
In the \citet{2023A&A...674A.113I} ($\rm ^{12}CO$) geometry, $\gamma$ indicates a shallower profile than in the other cases, but the rotation itself is significantly different from zero at the ${\sim}3\sigma$ level.
For the \citetalias{2026arXiv261107405H} geometry, we do not see significant differences between the single and epoch-dependent geometries.

We also calculate the optimized values of $(\omega_0, \gamma)$ for various geometries and plot them together with the literature geometries in Figure \ref{fig:geometry}(c).
Although we see some dependence on the geometries, the dependence is not very steep, and the results are consistent with Keplerian rotation.

\section{Discussion}

As suggested by \citetalias{2026arXiv261107405H} and confirmed in our analysis, the resulting pattern speed curve depends on the adopted geometry.
However, our results remain consistent with Keplerian rotation even with the \citetalias{2026arXiv261107405H} geometry.

The two analyses allow overlapping ranges of pattern speeds in the outer disk. For their adopted geometry, \citetalias{2026arXiv261107405H} find that the pattern speeds in their Figure~8 are consistent with zero within approximately $2\sigma$ beyond $\sim20$ au.
As they note, these measurements also allow for slow rotation. At many of the larger radii, where the expected local Keplerian speed is lower, the reported uncertainties also encompass the Keplerian value.

Differences in methodology may help explain why the two analyses yield different constraints with the same adopted geometry.
As mentioned above, we used the high-resolution DSHARP image as a template, which has 2.4 times as many effective beams in the radial direction as an image at the common resolution used for the other epochs.
Furthermore, we rely on the functional form of the pattern speed profile.
The high-resolution template retains spatial information when applying the rotation before convolution, and the assumed power-law profile links the pattern speeds across radii.
The persistence of a signal consistent with local Keplerian rotation when we adopt different geometries makes it difficult to attribute the full signal reported by \citetalias{2025NatAs...9.1672Y} to a geometric artifact.

However, we agree with \citetalias{2026arXiv261107405H} that future high-resolution observations will be essential for determining the spiral pattern speed more accurately, since they could reduce the sensitivity of the inferred pattern speed to the adopted geometry.

\begin{acknowledgments}
T.C.Y. acknowledges support from the European Union (ERC Starting Grant DiscEvol, project number 101039651) and from Fondazione Cariplo, grant No. 2022-1217. MB-A acknowledges funding from the European Union's Horizon Europe research and innovation programme under the Marie Skłodowska-Curie grant agreement No. 101281707 (InnerDisk). Views and opinions expressed are, however, those of the author(s) only and do not necessarily reflect those of the European Union, the European Research Council, or the European Research Executive Agency. Neither the European Union nor the granting authority can be held responsible for them.
This paper makes use of the following ALMA data: 2013.1.00226.S, 2013.1.00694.S, 2013.1.00798.S, 2016.1.00484.L, 2018.1.01055.L, and 2023.1.00525.S. ALMA is a partnership of ESO (representing its member states), NSF (USA) and NINS (Japan), together with NRC (Canada), NSTC and ASIAA (Taiwan), and KASI (Republic of Korea), in cooperation with the Republic of Chile. The Joint ALMA Observatory is operated by ESO, AUI/NRAO
and NAOJ. We acknowledge the use of ChatGPT (OpenAI) for coding assistance and improving the manuscript.
\end{acknowledgments}

\bibliography{sample701}{}
\bibliographystyle{aasjournalv7}



\end{document}